\documentclass[%
 amsmath,amssymb,
 aps,
prd,showpacs,onecolumn,superscriptaddress
]{revtex4-2} 

\usepackage{graphicx} % Include figure files
\usepackage{dcolumn} % Align table columns on decimal point

\usepackage{amsmath} 
\usepackage{amssymb} 
\usepackage{bm}
\usepackage{booktabs}
\usepackage{color}
\usepackage{diagbox}

\usepackage[caption=false]{subfig}
\usepackage[normalem]{ulem} 
\usepackage[dvipsnames]{xcolor} 
\usepackage{hyperref} 
\usepackage{bm} % bold math
\usepackage{amsthm,amsmath,amssymb} 
\usepackage{mathrsfs} 
\usepackage{url} 

\begin{document}

\preprint{APS/123-QED}

\title{Fermionic Love numbers of covariant loop quantum black holes}

\author{Rundong Tang}
\affiliation{School of Physics and Optoelectronics, South China University of Technology, Guangzhou 510641, China}

\author{Xiangdong Zhang} %
\email[Corresponding author: ]{scxdzhang@scut.edu.cn} 
\affiliation{School of Physics and Optoelectronics, South China University of Technology, Guangzhou 510641, China}

% \author{XingYu Zhong}
% \affiliation{Shanghai Astronomical Observatory, Shanghai, 200030, China} 
% \affiliation{School of Astronomy and Space Science, University of Chinese Academy of Sciences,Beijing, 100049, China}

\date{\today} % It is always \today, today,

\begin{abstract}
Tidal Love numbers characterize the static linear response of a field to an external tidal perturbation and provide a probe of black hole geometry. We investigate the fermionic tidal Love numbers of spherical, charged covariant effective black holes in loop quantum gravity by solving the static massless Dirac equation. Separation with spin-weighted spherical harmonics shows that the static fermionic tidal Love numbers depend only on the $rr$ component of the effective metric; consequently, the different branches of the 
$tt$ component give the same fermionic tidal Love numbers. The numerical results show that the fermionic tidal Love numbers are generically nonvanishing, except in the extremal case where the outer and inner horizons degenerate. This behavior is the same as in the Reissner–Nordström black hole spacetime, indicating that it is not controlled by the quantum parameter. Furthermore, the fermionic tidal Love numbers share the same exponent $\propto -2\ell+1$ as in the Reissner–Nordström background.
\end{abstract}
\maketitle

\section{INTRODUCTION}
Tidal Love numbers (TLNs) characterize the static linear response of a field to an external tidal perturbation and provide a probe of black hole geometry. When a self-gravitating body is placed in an external tidal field, it develops induced multipole moments, whose ratios to the applied field define the body's TLNs \cite{Love:1909yed,Binnington:2009bb,Damour:2009vw,Rodriguez:2026iot,Chakraborty:2026qru,rodriguez2026love}.

Explicit calculations of bosonic responses in general relativity (GR) have shown that several families of asymptotically flat black holes in four-dimensional spacetime have exactly vanishing TLNs \cite{Damour:2009vw,Binnington:2009bb,Chia:2020yla,Poisson:2014gka,Gurlebeck:2015xpa}. These results align with the no-hair theorem and underscore the unique nature of black holes among astrophysical compact objects \cite{Hui_2022,PhysRevD.5.2403}. Nonvanishing bosonic TLNs have by now been found in higher dimensions \cite{cardosoPhysRevD.100.124037,Kol:2012}, in theories of modified gravity and for exotic compact objects \cite{Cardoso:2019,Maggio_2021,cardoso2,cardoso3}, and even in GR but for dynamical tides \cite{dynamical1,dynamical2,dynamical3,dynamical4,dynamical5,dynamical6}, as well as for charged scalar fields and magnetic black holes \cite{Ma:2024few,Pereniguez:2025jxq}. The vanishing of bosonic TLNs has been understood as the consequence of a hidden ladder symmetry \cite{Hui:2021vcv,Hui:2022vbh,Charalambous:2021kcz,Zhouprl,Berens_2023}, which, as indicated by the works mentioned above, is broken in spacetimes beyond the asymptotically vacuum ones of GR.

Fermions are indispensable constituents of the real world. It is therefore important to investigate what happens to the Love numbers of fermionic fields, a question first raised for Kerr black holes in the seminal paper by Pani \cite{paniKerr}. The results show that fermionic fields induce nonvanishing TLNs \cite{paniKerr,PANG2026140555,pang2026extremal}. Furthermore, the authors of Refs. \cite{PANG2026140555,pang2026extremal} have investigated the static fermionic perturbations. By defining fermionic TLNs analogous to the bosonic ones, they find that the resulting static fermionic TLNs are generically nonvanishing, except for extremal Reissner–Nordstr$\ddot{\rm{o}}$m (RN) black holes. However, a geometric explanation of this behavior has not yet been found for the fermionic case. To gain further insight into this problem — in particular, to determine whether such a cancellation is valid only in GR or could remain robust even in theories beyond GR.

Quantum theories of gravity are widely expected to provide a fundamental resolution to the singularities and to intrinsically change the causal structure of spacetime \cite{Thiemann_2007}. Among the various approaches, loop quantum gravity (LQG) has emerged as one of the most promising candidates, owing to its nonperturbative formulation and its background independence \cite{doi:10.1142/S0218271807010894,maPhysRevD.94.044003,YANG2015343,Zhang:2011vi,Zhang:2011gn}: the theory is built from the holonomies of the Ashtekar–Barbero connection rather than from the metric, and it predicts a discrete spectrum for the geometric operators together with a minimal area gap, so that the Planck-scale structure of spacetime is no longer continuous and the classical singularities may be resolved \cite{Zhang:2021zfp,Yang:2022aec,Zhang:2021wex}.

In the study of loop quantum black holes (LQBHs), numerous models have been proposed in recent years, which typically replace the classical singularity by a quantum bounce and thereby provide new perspectives on resolving black hole singularities \cite{universe9070313,zhangxdPhysRevD.110.026002,singhPhysRevLett.121.241301,gambiniPhysRevLett.110.211301,Shi:2024vki,Ou:2025bbv}. However, most LQBH models continue to face theoretical challenges, most notably the breaking of diffeomorphism invariance: when the quantum corrections are implemented through a polymerization of the connection that depends on the phase-space variables — as in the standard $\bar{\mu}$-scheme holonomy corrections — the resulting effective constraint algebra generically fails to close, so that general covariance is lost and the effective line element introduced a posteriori is no longer guaranteed to arise from a diffeomorphism-invariant theory \cite{martinuniverse6080125,brahmaPhysRevD.92.045043,martinPhysRevD.102.046006}.

One approach focuses on constructing an effective Hamiltonian constraint that incorporates quantum gravity effects while preserving covariance, i.e. one whose constraint algebra is anomaly free. Such a constraint defines, by construction, a generally covariant effective dynamics that admits a well-defined line element and reduces to the classical black hole at large distances \cite{zhangcd6ks-d576,zhangconPhysRevD.111.L081504,1tyh-87sr}. The approach has subsequently been extended to the electrovacuum case with a cosmological constant \cite{rvm2-hwx9}, and the resulting metrics are regular and are specified by quantum-deformation functions rather than by additional classical fields; these are the covariant LQBH backgrounds considered here. By virtue of the covariance and symmetries, the perturbation operators of test fields encode the structural information of the effective LQBH background.

For covariant LQBHs, the boson static response to an external tidal field was studied by the authors of Ref. \cite{13lp-hydg}. They found that, in contrast to the classical four-dimensional black hole in GR, the bosonic TLNs of loop quantum black holes are generically nonzero. Moreover, the sign and magnitude of the TLNs depend on the spin and the multipole number of the external tidal field, and exhibit logarithmic running behavior at leading order, which means that the TLNs are no longer constants but depend on the distance. For other LQBH models, such as the Ashtekar–Olmedo–Singh (AOS) model \cite{aos1,aos2}, nonvanishing bosonic TLNs also occur \cite{aostln}. These studies reveal an essential difference in the spacetime structure between loop quantum gravity and classical GR, indicating a breaking of the ladder symmetry beyond classical GR.

However, the fermionic response of covariant LQBH solutions has not yet been investigated: the covariant models recalled above have so far been probed only through bosonic test fields. Since the vanishing of fermionic TLNs occurs in the electrovacuum case for the classical RN black holes, we focus on the neutral and charged covariant LQBHs with zero cosmological constant, four models in total, in order to examine the LQG effects and to gain a deeper understanding of the structure of these spacetimes and the fermionic respoonse beyond GR.

This paper is structured as follows. In Sec.(\ref{section:black hole solution}) we introduce
the covariant quantum-corrected black hole solutions and briefly discusse the structures of the event horizons. In Sec.(\ref{section:weyl equation}) we derive the Dirac equation for a
general spherically symmetric spacetime in ingoing Eddington coordinates. Then we separate the equations with the help of spin-weighted spherical harmonics. After the derivation of the radial equations, we obtain the general formalisms of the solutions and discuss how to extract the TLNs in Sec.(\ref{section:love number calculation}). Then in Sec.(\ref{section:numerical result}) we get the numerical results of the TLNs and compare between different models. The con-
clusions and discussions are presented in Sec.(\ref{section:conclusion}). Throughout the paper, we work in units $c = G = 1$ with signature $(+---)$, except where stated explicitly.

\section{EFFECTIVE SOLUTIONS OF COVARIANT LOOP QUANTUM BLACK HOLES}\label{section:black hole solution} 
In Ref.\cite{zhangcd6ks-d576,zhangconPhysRevD.111.L081504}, the authors proposed an algebraic framework to address the covariance issues in the construction of effective quantum-corrected black holes. We then present the effective metric describing
the underlying quantum dynamics of these models and briefly discuss their properties. A class of static, spherically effective solutions were obtained through the Hamiltonian constraint and the line element has the following form:
\begin{align}
    ds^2 = A(r)dt^2-\frac{dr^2}{B(r)}-r^2 (d\theta^2 + \sin^2 \theta d\phi^2).
\end{align}
The functions $A(r)$ and $B(r)$ depends on the background. We focus on two cases: the neutral case and the electro-vacuum case. For each of the effective metric, there are two covariant solutions, which we call the $tr-\rm{symmetric}$ and $tr-\rm{asymmetric}$ \cite{zhangcd6ks-d576,zhangconPhysRevD.111.L081504}:
\begin{align}
    tr-\mathrm{symmetric}: \quad A_1(r)=B_1(r)=f(r) \left[ 1 + \frac{\xi^2}{r^2} f(r) \right],
\end{align}
\begin{align}
   tr-\mathrm{asymmetric}: \quad A_2(r)=f(r),\quad B_2(r)=f(r) \left[ 1 + \frac{\xi^2}{r^2} f(r) \right].
\end{align}

The deviation from the classical GR comes from loop quantum gravity and is described by the parameter $\xi$, which we call the LQG parameter. However, the effective metrics come from the effective Hamiltonian constraint, and they are not the solution of the Einstein equation with quantum corrections. Note that the $tr-\rm{asymmetric}$ structure of the spacetime also comes from the effective Hamiltonian constraint.

\subsection{The neutrual black hole solution}
The neutral case for the effective BH metric was first derived by Zhang, Lewandowski, Ma, and Yang
through an effective Hamiltonian constraint that preserves general covariance. In the absence of electromagnetic fields, the function $f$ in the effective metric has the same expression as the Schwarzschild BH:
\begin{equation}
    f(r)=1-\frac{2M}{r},
\end{equation}
where $M$ denotes the black hole mass. Obviously, the effective metric reduces to the GR case when $\xi=0$ and the LQG correction can be regard as a deviation from the Schwarzschild BH. The radial dependence and the falloff
\begin{align}
    f(r) \left[ 1 + \frac{\xi^2}{r^2} f(r) \right]=1-\frac{2M}{r}+O(r^{-2}),
\end{align}
keeps the spherical symmetry and the asymptotically flat structure of the effective BH spacetime, resembling the Schwarzschild metric in the far zone. Note that for both the $tr-\rm{symmetric}$ and asymmetric cases, the zeros of metric functions $A(r)=0,\,B(r)=0$ gives one same solution $r_+=2M$, which is the location of the event horizon. The boundary conditions at both the event horizon and spatial infinity determine the perturbatively tidal response of the effective BH.

\subsection{The charged black hole solution}
In Ref.\cite{rvm2-hwx9}, this framework was further extended to the electro-vacuum case with a cosmological constant, leading to the derivation of several quantum-corrected black hole solutions:
\begin{align}
    f(r)=1-\frac{2M}{r}+\frac{Q^2}{r^2}-\frac{\Lambda r^2}{3},
\end{align}
where $Q$ is the electric charge and $\Lambda$ is the cosmological constant. In this paper we consider for the electro-vacuum case that $\Lambda=0$, thus the solution can be regarded as a deviation from the charged RN BH solution. It is worth noting that, for both the $tr-\mathrm{symmetric}$ and asymmetric cases, the effective dynamics can result in the same expressions of the electromagnetic four potential Ref.\cite{rvm2-hwx9}:
\begin{align}
    A_{\mu} dx^\mu=\frac{Q}{r}dt,
\end{align}
which is the same expression of that in the classical RN background. Similarly, the four potential is in general not the solution of the vacuum Maxwell equation.

Solving for the condition
\begin{align}
    A(r)=0,\,B(r)=0,
\end{align}
we obtain the values $r_{\pm}=M \pm \sqrt{M^2 - Q^2}$ as the horizons, with plus the outer horizon and minus the inner one.

We found that the horizons of both the neutral and charged cases are the same as the GR ones. Moreover, at the extremal case $Q\rightarrow M$ for the charged BH, the outer and inner horizons degenerate as in GR.

To conclude, the LQG parameter $\xi$ does not changes the location of the event horizon and the degenerate property of the extremal charged BH, while changes the properties of the spacetime, which would result in different tidal response of the test fields.

\section{THE WEYL EQUATION AND ITS SEPARATION}\label{section:weyl equation}
The Fermionic response is derived from the Dirac equation in curved spacetime. In the following we use the capital Latin alphabet to denote the spinor index. For simplicity we consider the massless spinor field case, for which the Dirac equation reduces to the Weyl equation \cite{Teukolsky1973,PANG2026140555}:
\begin{align}
    \nabla_{AA^{'}}\psi^{A}=0.
\end{align}
To solve this equation, we need to solve for the dyad components of the spinor:
\begin{align}
    \psi^{A}=\psi^{0} o^{A} + \psi^{1} \iota^{A}.
\end{align}

The equation is easily solved through the Newman-Penrose (NP) formalism \cite{newman_penrose,Geroch1973}, in which the quantities are projected onto a preferred set of orthonormal tetrads. For a general spherically symmetric BH solution:
\begin{align}
    ds^2 = A(r)dt^2-\frac{dr^2}{B(r)}-r^2 (d\theta^2 + \sin^2 \theta d\phi^2),
\end{align}
the metric functions are usually irregular at the horizon. In order to impose the regularity on the horizon, we pass to the ingoing Eddington–Finkelstein coordinates following Ref.\cite{pang2026extremal}:
\begin{align}
    v = t + r_*, \qquad \frac{d r_*}{d r} = \frac{1}{\sqrt{A(r)B(r)}},
\end{align}
in term of which the metric has a new form:
\begin{align}
    ds^2 = A(r) dv^2 - 2 \sqrt{\frac{A(r)}{B(r)}} dv dr - r^2 (d\theta^2 + \sin^2 \theta d\phi^2).
\end{align}
In such coordinates the metric function is regular at a non-degenerate horizon because the ratio $A(r)/B(r)$ is finite there. Then we choose the following null tetrads:
\begin{align}
    l^\mu &= \left( 1, \frac{\sqrt{AB}}{2}, 0, 0 \right), \\
    n^\mu &= \left( 0, -\sqrt{\frac{B}{A}}, 0, 0 \right), \\
    m^\mu &= \frac{1}{\sqrt{2}r} \left( 0, 0, 1, \frac{i}{\sin\theta} \right),
\end{align}
along with $\bar{m}$, the complex conjugate of $m$. Their squared norm are all zero and they satisfy the following relation:
\begin{align}
    g_{\mu\nu}l^{\mu}n^{\nu}=-g_{\mu\nu}m^{\mu}\bar{m}^{\nu}=1,
\end{align}
and all other inner products are 0. In the ingoing Eddington coordinates the vectors $l^\mu,\,n^\mu$ are both regular at the horizon. The only nonvanishing spin coefficients are \cite{Teukolsky1973}:
\begin{align}
    \rho = -\frac{\sqrt{AB}}{2r}, \qquad \varepsilon = \frac{1}{4}\sqrt{\frac{B}{A}} A', \qquad \mu = -\sqrt{\frac{B}{A}} \frac{1}{r}, \qquad \alpha = -\beta = -\frac{\cot\theta}{2\sqrt{2}}\frac{1}{r},
\end{align}
where the prime $'$ denotes the derivative with respect to coordinate $r$.

Defining the directional derivative:
\begin{align}
    D = l^\mu \nabla_\mu, \quad \Delta = n^\mu \nabla_\mu, \quad \delta = m^\mu \nabla_\mu, \quad \bar{\delta} = \bar{m}^\mu \nabla_\mu,
\end{align}
the Weyl equation can be translated to the equation for the components in the NP formalism, see Appendix~\ref{sec:appendix} and Ref.\cite{newman_penrose,pang2026extremal}:
\begin{equation}\label{eq:eq for spinor components}
    \begin{aligned}
    (D - \rho + \varepsilon)\psi^0 + (\bar{\delta} - \alpha + \pi)\psi^1 &= 0,\\
    (\delta - \tau + \beta)\psi^0 + (\Delta - \gamma + \mu)\psi^1 &= 0.
\end{aligned}
\end{equation}

Note that, since the NP quantities are all scalar fields, the four directional direvatives are just ordinary partial dirivatives (contracted with null tetrads). After substituting the expressions, we arrive at the following equations:
\begin{align}
    \left[ \partial_v + \frac{\sqrt{AB}}{2} \partial_r + \frac{\sqrt{AB}}{2r} + \frac{1}{4} \sqrt{\frac{B}{A}} f' \right] \psi^0 - \frac{1}{\sqrt{2}r} \bar{\eth} \psi^1 = 0,
\end{align}
\begin{align}
    -\sqrt{\frac{B}{A}} \left( \partial_r + \frac{1}{r} \right) \psi^1 - \frac{1}{\sqrt{2}r} \eth \psi^0 = 0,
\end{align}
where we have introduced two operators acting on a spin-$s$ field $\psi_s$ as \cite{pang2026extremal}
\begin{align}
    \eth \psi_s = -(\partial_\theta + i \csc\theta \, \partial_\varphi - s \cot\theta)\psi_s,\\
    \bar{\eth} \psi_s = -(\partial_\theta - i \csc\theta \, \partial_\varphi + s \cot\theta)\psi_s.
\end{align}

Rewriting the dyad components in the following form:
\begin{align}
    \psi^0 = e^{-i\omega v} \frac{R_-(r)}{r\sqrt{A}} S_{-}(\theta,\phi), \qquad \psi^1 = e^{-i\omega v} \frac{R_+(r)}{\sqrt{2}r} S_{+}(\theta,\phi),
\end{align}
we can separate Eq.(\ref{eq:eq for spinor components}) into radial and angular parts. For the radial part, we have:
\begin{align}
    \left( \frac{d}{dr} - \frac{2i\omega}{\sqrt{AB}} \right) R_- &= -\frac{\lambda}{r\sqrt{B}} R_+,\\\frac{dR_+}{dr} &= -\frac{\lambda}{r\sqrt{B}} R_-.
\end{align}

For the angular part, it is directly deduced that the angular functions $S_{\pm}(\theta,\phi)$ satisfy:
\begin{align}
    \eth S_- &= \lambda S_+,\\
    \bar{\eth} S_+ &= -\lambda S_-.
\end{align}
The two functions are the so-called spin-weighted spherical harmonics with the weight $\pm1/2$
\begin{align}
S_{\pm}(\theta,\phi)=Y^{(\pm1/2)}_{lm}(\theta,\phi)
\end{align}
with parameters $l=1/2,3/2,\,...$ and $\lambda=l+1/2$, since they satisfy the eigenequations on a two sphere. The two functions generalise the concept of spherical harmonics to expand arbitrary $\mathrm{spin-}s$ fields on a two sphere \cite{Teukolsky1973}.

\section{GENERAL FORMALISMS OF SOLUTIONS AND TLNS}\label{section:love number calculation}

\subsection{Definition of the tidal Love numbers for a test field}
The TLNs in astrophysics describe the deformability of a celestial body immersed in an external tidal field. In GR or beyond GR, the concept of the TLNs can be generalized to the static (linear) response of a test field to an external field, which describes the profile from the perturbation equation satisfied by the test field. The general fomalisms of the perturbation equations can be written as \cite{rodriguez2026love}:
\begin{align}
    \hat{L} \phi(r)=0,
\end{align}
with $\hat{L}$ the operator describing the perturbations. In GR the equation corresponds to the Regge-Wheeler equation for the axial part in Schwarzschild spacetime or the radial Teukolsky equation in Kerr spacetime, for generic spin weight, respectively. The asymptotic behavior of the solution at spatial infinity has the general form:
\begin{align}
    \phi(\tilde{r}) \sim \tilde{r}^{\ell+1}[1 + \mathcal{O}(\tilde{r}^{-1})] + \kappa \tilde{r}^{-\ell}[1 + \mathcal{O}(\tilde{r}^{-1})],
\end{align}
The solution contains a growing mode, which can be regarded as the external tidal field, and a decaying mode, which is understood as the induced response. The ratio of the coefficient of the decaying mode and the growing mode, $\kappa$, is defined as the dimensionless tidal Love number \cite{paniKerr,rodriguez2026love}. Note that the rescaled radial coordinate $\tilde{r}$ are chosen so that $\kappa$ is dimensionless. In GR, the bosons ($s=0,1,2$) have vanishing TLNs and fermions ($s=1/2$) have non-vanishing TLNs.

\subsection{Extraction of the Love numbers}
Setting $\omega\rightarrow0$, the radial equations can be written in a more compact form:
\begin{align}\label{eq:static radial}
    \frac{d}{dy} R_{\pm} = -\lambda R_{\mp},
\end{align}
where we have defined a new variable
\begin{align}
     \frac{dy}{dr}=\frac{1}{r\sqrt{B(r)}}.
\end{align}
By taking the derivative with respect to the new variable on both sides of Eq.(\ref{eq:static radial}), we obtain the respective second order equaiton of the two radial functions:
\begin{align}
    \left(\frac{d^2}{dy^2} -\lambda^2 \right)R_{\pm} = 0.
\end{align}
Note that the metric function $f$ appears nowhere. The value of the variable $y$ is thus determined from the integral
\begin{align}
    y(r) = \int_{r_+}^{r} \frac{dr}{r\sqrt{B(r)}},
\end{align}
with the integral constant chosen so that the variable vanish on the horizon.

The second order equations permit two linearly independent solutions and, without loss of generality, we can set:
\begin{align}\label{eq:general solution of R}
    R_-(r)=ae^{\lambda y}+be^{-\lambda y}, \quad R_+(r)=-ae^{\lambda y}+be^{-\lambda y},
\end{align}
with $a,b$ arbitrary constants.

For a physical tidal response, we impose regularity at the horizon and match the solution to the asymptotic expansion containing both the growing tidal field and the decaying induced response. Since the null tetrads are all regular at the horizon, the physical boundary condition requires that the components of the spinor fields are finite. To impose the physical boundary condition at the horizon, we observe that $\psi^0\propto f^{-1/2}h^{-1/2}R_-$ and $psi^1\propto h^{-1/2}R_+$ and $f^{-1/2}$ diverges at the horizon. In order to keep finite, the function $R_-$ must decay faster than $f^{-1/2}$. From Eq.(\ref{eq:general solution of R}) and the fact that $y(r_+)=0$ at the horizon, we have
\begin{align}
    R_-=a+b,
\end{align}
the unique value to keep $\psi^0$ finite is that $a+b=0$. Choosing $a=1/2$ for the overall normalization gives the regular solutions:
\begin{align}
    R_-(r)=\frac{1}{2}(e^{\lambda y}-e^{-\lambda y}), \quad R_+(r)=-\frac{1}{2}(e^{\lambda y}+e^{-\lambda y}).
\end{align}

Since the solutions are valid over the region between the horizon and the spatial infinity, we can read off the TLNs from the expansions at infinity $r\rightarrow +\infty$ directly. The falloff of the function:
\begin{align}
    \frac{1}{r\sqrt{B(r)}} \propto \frac{1}{r}+O(\frac{1}{r^2}) \quad \mathrm{as} \quad r\rightarrow+\infty
\end{align}
indicates that the new variable approaches \cite{pang2026extremal}:
\begin{align}
    y(r) = \lim_{r\to +\infty} \int_{r_+}^{r} \frac{dr}{r\sqrt{B(r)}} = \ln\frac{r}{r_+}+y_0+O(\frac{1}{r}),
\end{align}
at spatial infinity, with the constant:
\begin{align}
    y_0=\lim_{r \rightarrow +\infty}\left(\int_{r_+}^{r} \frac{dr}{r\sqrt{B(r)}}-\ln\frac{r}{r_+}\right).
\end{align}
Thus, the expansions of the radial functions at spatial infinity reads:
\begin{align}
    R_-(r) = \frac{1}{2} e^{\lambda y_0} \left(\frac{r}{r_+}\right)^\lambda [1 + O(r^{-1})] - \frac{1}{2} e^{-\lambda y_0} \left(\frac{r}{r_+}\right)^{-\lambda} [1 + O(r^{-1})],
\end{align}
\begin{align}
    R_+(r) = -\frac{1}{2} e^{\lambda y_0} \left(\frac{r}{r_+}\right)^\lambda [1 + O(r^{-1})] - \frac{1}{2} e^{-\lambda y_0} \left(\frac{r}{r_+}\right)^{-\lambda} [1 + O(r^{-1})],
\end{align}
and the TLNs are by definition the ratio of the decaying to the growing coefficient
\begin{align}\label{eq:fermi tln}
    \kappa = \mathcal{F}_{\pm \frac{1}{2}lm} = \pm \exp\left(-2\lambda y_0\right) = \pm \exp\left[-(2l + 1)y_0\right], \qquad l = \frac{1}{2}, \frac{3}{2}, \cdots
\end{align}

As an example and classical limit, we present the expression in the RN BH. For the RN metric
\begin{align}
    B(r)=1-\frac{2M}{r}+\frac{Q^2}{r^2},
\end{align}
the constant $y_0$ has an analytic expression
\begin{align}
    y_0&=\lim_{r \rightarrow +\infty}\left\{-\frac{1}{2} \log\left[M^2 - Q^2\right] - \log\left[\frac{r}{M + \sqrt{M^2 - Q^2}}\right] + \log\left[-M + r + \sqrt{Q^2 - 2Mr + r^2}\right]\right\}\\
    &=\log\left[\frac{2\left(M + \sqrt{M^2 - Q^2}\right)}{\sqrt{M^2 - Q^2}}\right].
\end{align}
The extremal limit $Q\to M$ results in $y_0 \to -\infty$ and thus \cite{PANG2026140555}
\begin{align}
    \mathcal{F}_{\pm \frac{1}{2}lm} =\pm 2^{-(2\ell+1)} \left( \frac{\sqrt{M^2 - Q^2}}{M + \sqrt{M^2 - Q^2}} \right)^{2\ell+1}\to 0.
\end{align}

It is worth noting that by virtue of the definition of the TLNs, it does not distinguish the $tr\rm{-symmetric}$ and asymmetric models, since only the $rr$ component of the metric enters the expression and $tt$ component appear nowhere in the calculation.

\section{Numerical Results}\label{section:numerical result}
All numerical results in this section are obtained with $M=1$ so that the electric charge satisfies $0\le Q\le 1$. For a given effective metric we compute the asymptotic constant $y_0$ by numerically integrating $y(r)=\int_{r_+}^{r} dr/[r\sqrt{B(r)}]$ from the outer horizon to a large radius setted as $R=10^{15}$, subtracting the logarithmic term $\ln(R/r_+)$, and extrapolating $R\to +\infty$. The integrand is integrable at a nondegenerate horizon and falls off as $1/r$ at infinity, so this subtraction extracts $y_0$ accurately. Near extremality, where the integral converges more slowly, we increase the near-horizon resolution and verify that the extracted TLNs are stable under variations of the infrared cutoff and the integration step. The quoted digits are insensitive to these numerical choices.

We display the positive-spin-weight TLNs $\kappa=\mathcal{F}_{+\frac12\ell m}$; the negative-spin-weight results are equal in magnitude and opposite in sign, as implied by $\mathcal{F}_{\pm\frac12\ell m}=\pm\exp[-(2\ell+1)y_0]$. Since the static massless fermionic response depends only on $B(r)$, the $tr$-symmetric and $tr$-asymmetric branches give identical TLNs for the same parameters. The numerical results below therefore apply to both covariant branches, and the branch dependence of $A(r)$ affects neither the static radial equation nor the extraction of $\kappa$.

\subsection{The neutral quantum black hole}
\begin{figure}
    \centering
    \includegraphics[width=0.85\linewidth]{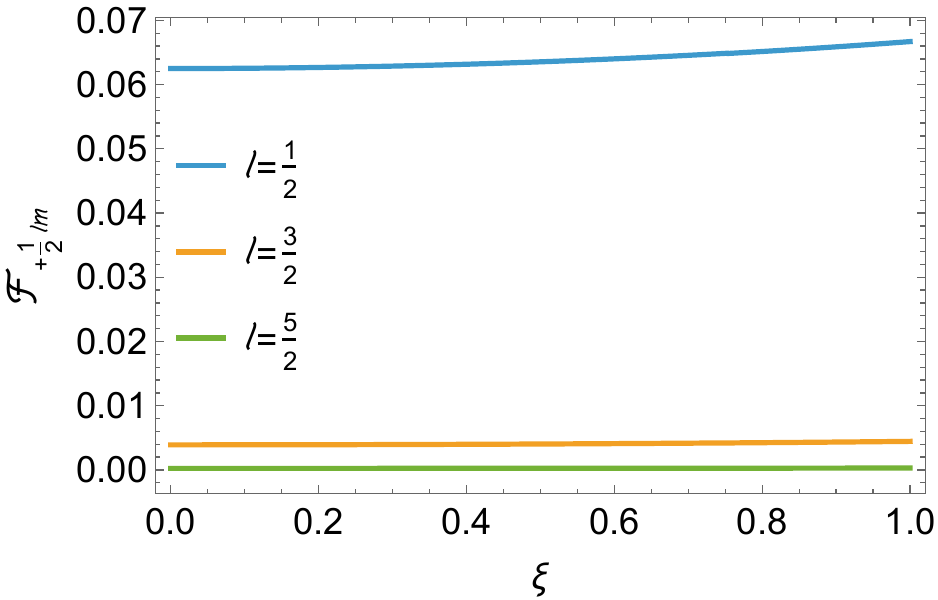}
    \caption{Fermionic TLNs $\mathcal{F}_{+\frac12\ell m}$ of neutral covariant LQBHs as functions of the LQG parameter $\xi$ for $\ell=1/2$, $3/2$, and $5/2$, with parameter $M=1$. The TLNs increase monotonically with $\xi$ and are suppressed exponentially with increasing $\ell$. The curves are identical for the $tr$-symmetric and $tr$-asymmetric branches because the static massless fermionic response depends only on $B(r)$.}
    \label{fig:neutral love number}
\end{figure}

For the neutral covariant LQBHs, the only deviation from the Schwarzschild geometry is controlled by $\xi$, and the metric function entering the TLN calculation is $B(r)=f(r)[1+\xi^2 f(r)/r^2]$ with $f(r)=1-2M/r$. Figure~\ref{fig:neutral love number} shows $\mathcal{F}_{+\frac12\ell m}$ for $\ell=1/2,3/2,5/2$ as a function of $\xi$. For all three multipoles the TLN increases monotonically with $\xi$ and the growth is smooth. The $\ell=1/2$ curve has a definite positive slope, while the larger-$\ell$ curves are visibly flatter in absolute value because of the exponential suppression.

The absolute magnitude of the response is controlled by $\exp[-(2\ell+1)y_0]$. The LQG correction modifies $B(r)$ in the near-horizon region and reduces $y_0$, which enhances $\mathcal{F}_{+\frac12\ell m}$. Since the exponent is proportional to $2\ell+1$, the absolute value of the TLN drops rapidly with increasing multipole number. This explains why the $\ell=1/2$ response is of order $10^{-2}$, whereas the $\ell=3/2$ and $\ell=5/2$ responses are of order $10^{-3}$ and $10^{-4}$, respectively. The endpoint values in Table~I make this hierarchy explicit: for $\ell=3/2$ the TLN increases from $0.0039$ at $\xi=0$ to $0.0044$ at $\xi=1$, while for $\ell=5/2$ it increases from $0.0002$ to $0.0003$. Although the absolute change is small for large $\ell$, the relative change can be appreciable because a modest decrease in $y_0$ is amplified by $2\ell+1$ in the exponent. Thus the lowest multipole is the most favorable for an absolute measurement, while higher multipoles are more sensitive to the relative size of the LQG correction.

The monotonic enhancement with $\xi$ is a robust feature of the neutral covariant LQBHs and is independent of the covariant branch. It follows from the LQG term in $B(r)$ being positive for $r>r_+$ and most important at intermediate radii, where it reduces the integral defining $y_0$. The response is therefore enhanced without changing the horizon location $r_+=2M$ which is similar to the bosonic results \cite{13lp-hydg}. The effect is modest for small $\xi$, and the near-flatness of the $\ell=1/2$ curve in Figure~\ref{fig:neutral love number} indicates that a precise measurement of the lowest multipole would be required to constrain $\xi$ through this observable alone.

\subsection{The charged quantum black hole}
\begin{figure}
    \centering
    \subfloat[\(\ell=\frac{1}{2}\)]{
        \includegraphics[width=0.5\textwidth]{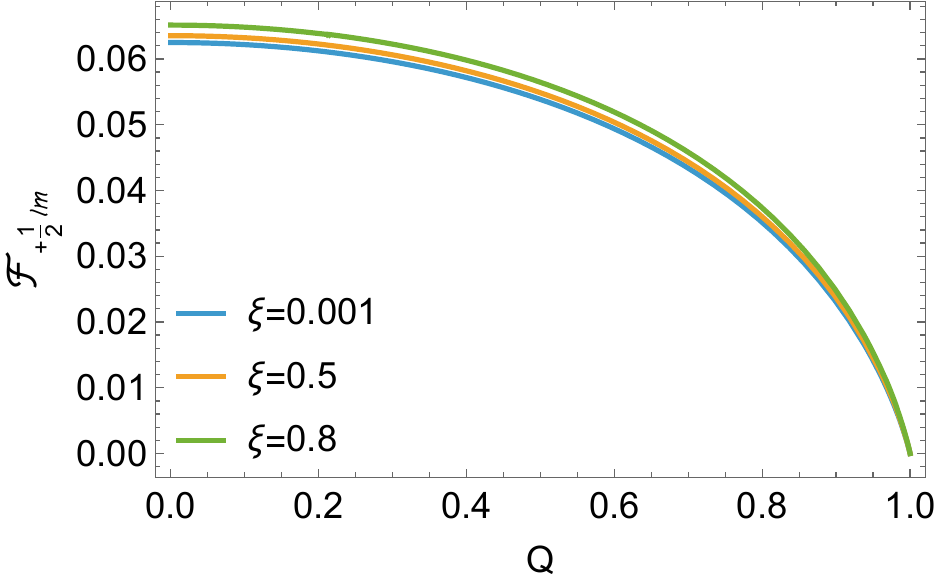}
    }
    \vspace{2em}
    
    \subfloat[\(\ell=\frac{3}{2}\)]{
        \includegraphics[width=0.5\textwidth]{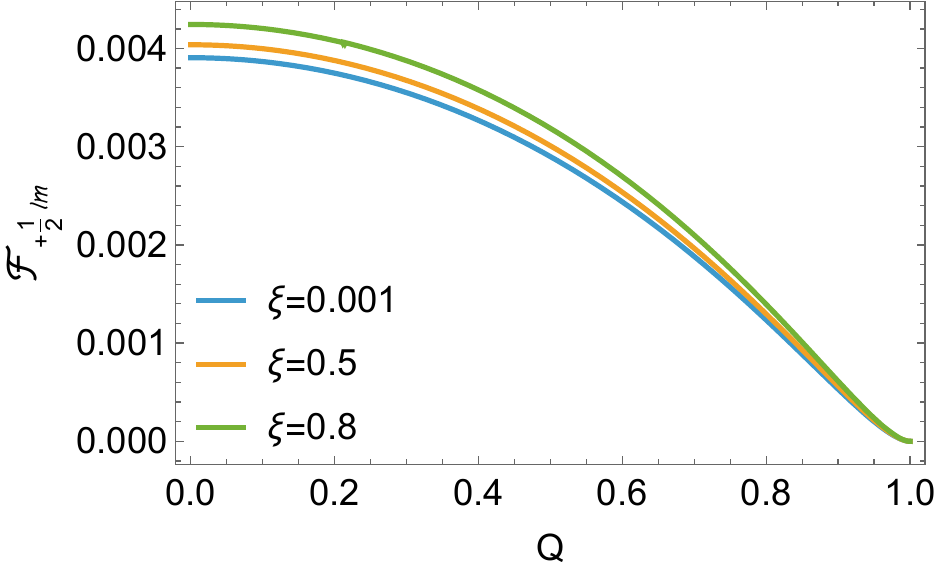}
    }
    \vspace{2em}
    
    \subfloat[\(\ell=\frac{5}{2}\)]{
        \includegraphics[width=0.5\textwidth]{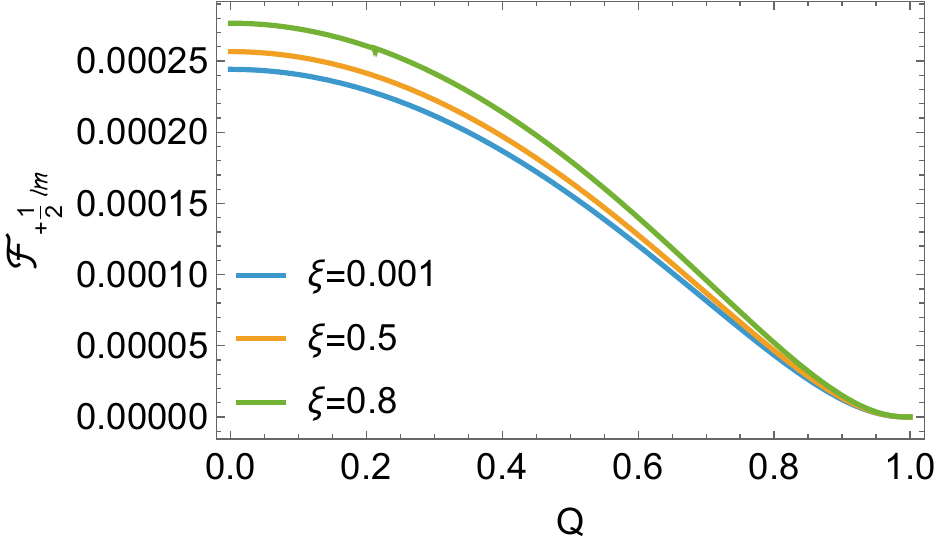}
    }
    \caption{Fermionic TLNs $\mathcal{F}_{+\frac12\ell m}$ of charged covariant LQBHs as functions of the electric charge $Q$ for $\xi=0.001$ (blue), $0.5$ (orange), and $0.8$ (green), with $M=1$. Panels (a), (b), and (c) correspond to $\ell=1/2$, $3/2$, and $5/2$, respectively. For fixed $\xi$, the TLNs decrease monotonically with $Q$ and vanish in the extremal limit $Q\to M$, where all curves converge; at fixed non-extremal $Q$, they increase with $\xi$, showing that LQG corrections enhance the response relative to the RN BH even though the horizon location is unchanged.}
    \label{fig:charged love number}
\end{figure}

We now turn to the charged covariant LQBHs, where the effective metric is characterized by both $Q$ and $\xi$, while the horizon locations remain $r_\pm=M\pm\sqrt{M^2-Q^2}$. Figure~\ref{fig:charged love number} shows the positive-spin-weight TLN for $\ell=1/2,3/2,5/2$ as a function of $Q$ for $\xi=0.001,0.5,0.8$. The choice $\xi=0.001$ represents the small quantum correction expected in a phenomenological regime and lies close to the RN BH result, whereas $\xi=0.5$ and $\xi=0.8$ exhibit the dependence on the LQG parameter over a wider range.

For fixed $\xi$, the TLN decreases monotonically as $Q$ increases and vanishes in the extremal limit $Q\to M$. This behavior is common to all three multipoles and is consistent with the RN BH case. At fixed non-extremal charge, the TLN increases with $\xi$. The LQG correction therefore enhances the fermionic tidal response of the charged BH relative to the RN BH case. The enhancement is most significant in the non-extremal regime and becomes smaller as $Q\to M$, where all curves converge to zero. This shows that near extremality the degenerate-horizon structure dominates over the LQG parameter, whereas away from extremality the fermionic TLN retains sensitivity to the quantum correction. The spread among the curves is largest at small $Q$ and shrinks as $Q$ increases. At $Q\to0$ the charged curves connect continuously to the neutral results for the same $\xi$, which provides a useful consistency check of the numerical procedure.

For observational purposes, the lowest multipole remains the most favorable for an absolute measurement, while a ratio of different multipoles could in principle reduce uncertainties in the overall amplitude and isolate the relative quantum correction.

The curve with $\xi=0.001$ lies close to the RN BH result over the entire non-extremal range, as expected for a small quantum correction. The deviation grows with $\xi$ and is largest at small $Q$, where the horizon is far from degeneracy and the LQG term in $B(r)$ has the largest relative effect. As $Q\to M$, the curves with different $\xi$ merge and vanish together, confirming that the extremal limit is governed by the degenerate horizon rather than by the quantum parameter. This behavior is physically important: fermionic TLN vanishes in the extremal limit $Q\to M$, which is consistent with the RN behavior. The same vanishing fermionic TLNs in the extremal case indicates an additional hidden symmetry rather than the bosonic ladder symmetry, since the latter is broken suggested by the nonvanishing bosonic TLNs of the two covariant effective metrics.

\begin{table}[t]
    \large
    \centering
    \tabcolsep 60pt
    \begin{tabular}{ccc}
    \toprule
                      & $\xi=0.0$ & $\xi=1.0$\\
    \hline
    $\ell=3/2$ & 0.0039  &  0.0044\\
    $\ell=5/2$ & 0.0002  &  0.0003\\
    \bottomrule
    \end{tabular}
    \caption{Fermionic TLNs $\mathcal{F}_{+\frac12 \ell m}$ of neutral covariant LQBHs at $\xi=0$ and $\xi=1$ for $\ell=3/2$ and $5/2$, in units $M=1$. These values correspond to the endpoints of the higher-multipole curves in Figure~\ref{fig:neutral love number} and show that the TLNs increase with $\xi$ while remaining exponentially suppressed at larger $\ell$.}
    \label{tab:some value of tln}
\end{table}

\section{CONCLUSIONS AND DISCUSSIONS}\label{section:conclusion}

In this work we have investigated the static fermionic TLNs of neutral and charged covariant effective black holes in loop quantum gravity with vanishing cosmological constant. Our motivation is twofold. First, fermionic TLNs are known to be generically nonvanishing for several black-hole backgrounds in GR, in contrast to the vanishing bosonic TLNs of asymptotically flat black holes, and they therefore provide a qualitatively different probe of black-hole geometry. Second, covariant LQBHs offer a controlled effective framework in which the quantum-gravity corrections are encoded in the metric while the horizon radius may remain unchanged. These features make covariant LQBHs particularly well suited to addressing the question of whether the tidal response can reveal quantum-geometry modifications that are invisible to horizon-based observables.

We solved the static massless Dirac equation in ingoing Eddington–Finkelstein coordinates, imposed regularity at the event horizon, and matched the solution to the asymptotic expansion containing both the growing external tidal field and the decaying induced response. The TLNs were then extracted from the ratio of the decaying to the growing coefficients. For a general spherically symmetric effective metric, the static radial equations reduce to a single second-order equation in the variable $y(r)=\int_{r_+}^{r} dr/[r\sqrt{B(r)}]$, and the resulting fermionic TLNs take the form $\kappa=\pm \exp[-(2\ell+1)y_0]$, where $y_0$ is the asymptotic constant determined by the $rr$ component of the metric. A central structural result of our analysis is that the static fermionic TLNs depend only on $B(r)$, i.e. on the $rr$ component of the effective metric, while the $tt$ component $A(r)$ does not enter. Consequently, the $tr$-symmetric and $tr$-asymmetric covariant branches, which differ in their $tt$ components but share the same $rr$ component, yield identical fermionic TLNs. This degeneracy is a robust feature of the static massless fermionic response and implies that such TLNs alone cannot distinguish the two covariant branches.

For neutral covariant LQBHs, the only deviation from the Schwarzschild geometry is controlled by the LQG parameter $\xi$. We found that the fermionic TLNs of positive spin weight increase monotonically with $\xi$ for all multipoles considered, $\ell = 1/2, 3/2$ and $5/2$. The enhancement is most pronounced for the lowest multipole, whereas for larger $\ell$ the absolute magnitude is strongly suppressed by the exponential factor in $\kappa$. This behavior can be understood from the fact that the LQG correction modifies $B(r)$ near the horizon and thereby reduces $y_0$, which in turn enhances the tidal response.

While for charged covariant LQBHs, the effective metric is characterized by both the electric charge $Q$ and the LQG parameter $\xi$, while the horizon radii are still given by $r_\pm=M\pm\sqrt{M^2-Q^2}$, exactly as in the RN solution. We found that, for fixed $\xi$, the fermionic TLN decreases monotonically as $Q$ increases and vanishes in the extremal limit $Q\to M$, the same behavior as for the classical RN black hole in GR. This is consistent with the fact that the horizon becomes degenerate at extremality, which causes $y_0$ to diverge and hence $\kappa\to0$. At fixed non-extremal charge, the fermionic TLN increases with $\xi$, so that the LQG correction enhances the fermionic tidal response relative to the RN case. The deviation from the RN result is most pronounced in the non-extremal regime and is suppressed as the black hole approaches extremality, where all curves converge to zero. This shows that near extremality the degenerate-horizon structure dominates over the LQG parameter.

The numerical results invite a direct comparison with the bosonic TLNs. The vanishing of the bosonic TLNs for asymptotically flat black holes in GR is understood as a consequence of a hidden ladder symmetry. For the covariant LQBHs considered here, the results of Ref. \cite{13lp-hydg} show that the bosonic TLNs are nonvanishing, which indicates that the LQG parameter breaks the ladder symmetry. The fermionic sector, however, behaves differently: although the bosonic TLNs are nonzero for generic $\xi$ and $Q$, the fermionic TLNs still vanish in the extremal limit $Q\to M$ for all multipoles and all $\xi$ considered here, with $\kappa$ independent of $\xi$. The extremal vanishing instead suggests that the fermionic tidal response is protected by a different hidden symmetry. Moreover, this distinction between the static bosonic and fermionic responses is the most distinctive outcome of the present analysis, and it identifies the extremal charged black hole as the cleanest setting for probing this difference.

Taken together, our results extend the study of TLNs beyond GR and beyond the bosonic sector. They also sharpen the contrast between bosonic and fermionic tidal responses: while the bosonic TLNs vanish for several asymptotically flat black holes in GR, the fermionic ones are generically nonvanishing and yet vanish in the extremal case even in the covariant LQG backgrounds beyond GR \cite{PANG2026140555}. At the same time, several natural directions for future work remain, including axisymmetric black holes beyond GR, dynamical and frequency-dependent fermionic responses, self-gravitating fermionic fields, and extensions to other loop quantum black hole models \cite{aos1,aos2,shi2026lqginspiredblackholesolutions}.

\section*{ACKNOWLEDGEMENTS}
This work is supported by the National Natural Science Foundation of China (NSFC) with Grant No.12275087.

\appendix
\section{Dirac equations in the Newman-Penrose formalism}\label{sec:appendix}
In this appendix we will provide a brief deduction of the Dirac equations in curved spacetime to the NP fomalisms. More details can be seen in Ref.\cite{newman_penrose} and we will not refer very frequently.

A left chiral, 2-component Weyl spinor can be expanded by two basis vectors in the spinor space, namely the dyads $(o^A,\,\iota^A)$ for the upper indices and $(o_A,\,\iota_A)$ for the lower indices \cite{newman_penrose}. The general expansion for a Weyl spinor $\psi^A$ is
\begin{align}
    \psi^{A}=\psi^{0} o^{A} + \psi^{1} \iota^{A}.
\end{align}
The right chiral Weyl spinor space is defined as the complex conjugate of the left chiral spinor with primed indices $(\bar{o}^{A'},\,\bar{\iota}^{A'})$.
Moreover, we denote the dyads by
\begin{align}
    (o^A,\,\iota^A)=\left((\eta_0)^A,(\eta_1)^A\right).
\end{align}

Then we introduce the skew metrics $\epsilon^{AB}$ and $\epsilon^{A'B'}$ for the contraction, raising and lowering indices of the two kinds of Weyl spinors, antisymmetric with components in any coordinates:
\begin{align}
    \epsilon^{01}=\epsilon^{0'1'}=\epsilon_{01}=\epsilon_{0'1'}=1.
\end{align}
Note that the skew metric can be rewritten as:
\begin{align}
    \epsilon^{AB}=o^A \iota^B-o^B \iota^A.
\end{align}
In the following we only work in the left chiral case since the right chiral can be recasted in the same way.
The rules for raising and lowering indices are defined as
\begin{align}
    \psi^A=\epsilon^{AB} \psi_{B},\quad \psi_A=\psi^{B} \epsilon_{BA},
\end{align}
and the contraction between spinor indices is:
\begin{align}
    \epsilon^{AB} \psi_A \xi_B=\psi_A \xi^A.
\end{align}

It is necessary to introduce the spinor-tensor equivalence. The spinor equivalent of any tensor is a quantity having each tensor index replaced by a pair of spinor indices, one unprimed and one primed. Defining a set of $(2\times2)$ Hermitian matrices, which satisfy
\begin{align}\label{eq:sigma matrix}
    g_{\mu\nu}\sigma^{\mu}{}_{AB'}\sigma^{\nu}{}_{CD'} = \epsilon_{AC}\epsilon_{B'D'},
\end{align}
with $(\mu,\,\nu)=(0,1,2,3)$, we can rerwite a spinor as
\begin{align}
    \psi^{AB'CD'}{}_{EF'} = \sigma_\lambda{}^{AB'}\sigma_\mu{}^{CD'} \psi^{\lambda\mu}{}_\nu \sigma^\nu{}_{EF'},
\end{align}
and inversely a tensor
\begin{align}
    X^{\lambda\mu}{}_\nu = \sigma^\lambda{}_{AB'}\sigma^\mu{}_{CD'} X^{AB'CD'}{}_{EF'} \sigma_\nu{}^{EF'}.
\end{align}
Futhermore, from Eq.(\ref{eq:sigma matrix}) we can see that the components
\begin{align}
    \sigma^\mu{}_{00'}, \quad \sigma^\mu{}_{11'}, \quad \sigma^\mu{}_{01'}, \quad \sigma^\mu{}_{10'}
\end{align}
satisfy the same orthogonality relations as the null vectors. We can observe that the components can be related to the null vectors as:
\begin{align}
    &l^\mu=\sigma^\mu{}_{00'}=\sigma^\mu{}_{AB'} o^A \bar{o}^{B'},\\
    &n^\mu=\sigma^\mu{}_{11'}=\sigma^\mu{}_{AB'} \iota^A \bar{\iota}^{B'},\\
    &m^\mu=\sigma^\mu{}_{01'}=\sigma^\mu{}_{AB'} o^A \bar{\iota}^{B'},\\
    &\bar{m}^\mu=\sigma^\mu{}_{10'}=\sigma^\mu{}_{AB'} \iota^A \bar{o}^{B'}.
\end{align}

For the calculation of spinor fields, we need the covariant derivatives acting the spinor fields, like the tensors. Similar to the tensorial covariant derivative, we can define for the spinor fields in the help of the spin affine connection $\Gamma^A{}_{B\mu}$:
\begin{align}
    &\nabla_a\psi^{A} = \partial_a \psi_{A} + \psi^B \Gamma^A{}_{B\mu},\\
    &\nabla_a\psi_{A} = \partial_a \psi_{A} - \psi_B \Gamma^B{}_{A\mu}.\\
\end{align}
Note that the spin affine connection mixes the spinorial and tensorrial indices, the components can be calculated and related to the spin coefficients by the following definition:
\begin{align}
    \Gamma_{MNIJ'}=\nabla_{\mu}(\eta_{M})_A \left[(\eta_{N})^{A}\sigma^{\mu}_{IJ'}\right],
\end{align}
or equivalently,
\begin{align}
    \Gamma_{MNIJ'} = \frac{1}{2} \epsilon^{L'K'} \sigma^\mu{}_{MK'} \sigma^\nu{}_{IJ'} \nabla_\nu \sigma_{\mu NL'}.
\end{align}
where we use the capital Latins to denote the component index rather than the spinor index. Replacing the sigma matrices by the null tetrads and defining the general rotation coefficients
\begin{align}
    &\omega_{ijk} = (e_i)^\mu (e_j)_{\mu;\nu} (e_k)^\nu\\
    &(e_i)^\mu=(l^\mu,\,n^\mu,\,m^\mu,\,\bar{m}^\mu)
\end{align}
gives the following relationship

\begin{align}
\kappa &= \omega_{311}, \\
\rho &= \omega_{314}, \\
\sigma &= \omega_{313}, \\
\tau &= \omega_{312}, \\
\nu &= -\omega_{422}, \\
\mu &= -\omega_{423}, \\
\lambda &= -\omega_{424}, \\
\pi &= -\omega_{421},\\
\varepsilon &= \frac{1}{2}(\omega_{211} - \omega_{431}), \\
\gamma &= \frac{1}{2}(\omega_{212} - \omega_{432}), \\
\alpha &= \frac{1}{2}(\omega_{214} - \omega_{434}), \\
\beta &= \frac{1}{2}(\omega_{213} - \omega_{433}),
\end{align}
or equivalently
\begin{equation*}
\Gamma_{MNIJ'} =
\renewcommand{\arraystretch}{1.5}
\begin{array}{|c|c|c|c|}
\hline
\text{\diagbox{\(IJ'\)}{\(MN\)}} & 00 & \begin{array}{@{}c@{}} 01 \\[-0.3ex] \text{or} \\[-0.3ex] 10 \end{array} & 11 \\
\hline
00' & \kappa & \epsilon & \pi \\
\hline
10' & \rho & \alpha & \lambda \\
\hline
01' & \sigma & \beta & \mu \\
\hline
11' & \tau & \gamma & \nu \\
\hline
\end{array}
\end{equation*}
together with their complex conjugate.

Then for the Dirac equation
\begin{align}
    \nabla_{AA'}\psi^A=0,
\end{align}
we can transform to the tensorial equivalence by use of the sigma matrices
\begin{align}
    \sigma^{\mu}_{AA'} \nabla_{\mu} \psi^A=\sigma^{\mu}_{AA'}(\partial_\mu \psi^A+\Gamma^A _{\quad \nu\mu}\psi^\nu)=\sigma^{\mu}_{AA'}(\partial_\mu \psi^A+\epsilon^{AB}\Gamma_{B\nu\mu}\psi^\nu).
\end{align}
Therefore we have totally two equations. For the $0'$ component:
\begin{align}
    \sigma^{\mu}_{A0'}(\partial_\mu \psi^A+\epsilon^{AB}\Gamma_{B\nu\mu}\psi^\nu) &=\sigma^{\mu}_{00'}(\partial_\mu \psi^0+\epsilon^{0B}\Gamma_{B\nu\mu}\psi^\nu)+\sigma^{\mu}_{10'}(\partial_\mu \psi^1+\epsilon^{1B}\Gamma_{B\nu\mu}\psi^\nu)\\
    &=D\psi^0+\Gamma_{1000'}\psi^0 +\Gamma_{1100'}\psi^1 + \bar{\delta}\psi^1-\Gamma_{0010'}\psi^0 - \Gamma_{0110'}\psi^1
\end{align}
From the definition of NP:
\begin{align}
    \Gamma _{1000'}=\epsilon,\quad \Gamma _{0010'}=\rho,\quad \Gamma _{1100'}=\pi,\quad \Gamma _{0110'}=\alpha
\end{align}
the final formalism is
\begin{align}
    \sigma^{\mu}_{A0'}(\partial_\mu \psi^A+\epsilon^{AB}\Gamma_{B\nu\mu}\psi^\nu) &=D\psi^0+\Gamma _{1000'}\psi^0 -\Gamma _{0010'}\psi^0 + \bar{\delta}\psi^1+ \Gamma _{1100'}\psi^1- \Gamma _{0110'}\psi^1\\
    &=(D+\epsilon-\rho)\psi^0 + (\bar{\delta}+\pi-\alpha)\psi^1.
\end{align}
Similarly we have the $1'$ component for the equation:
\begin{align}
    \sigma^{\mu}_{A1'}(\partial_\mu \psi^A+\epsilon^{AB}\Gamma_{B\nu\mu}\psi^\nu)=(\delta+\beta-\tau)\psi^0 + (\Delta+\mu-\gamma)\psi^1.
\end{align}

\bibliography{reference} % Produces the bibliography via BibTeX.

@article{Ou:2025bbv,
    author = "Ou, Minyan and Zhang, Xiangdong",
    title = "{Quantum Oppenheimer-Snyder models in loop quantum cosmology with Lorentz term}",
    eprint = "2508.01183",
    archivePrefix = "arXiv",
    primaryClass = "gr-qc",
    doi = "10.1103/d4fp-nwbf",
    journal = "Phys. Rev. D",
    volume = "112",
    number = "12",
    pages = "126016",
    year = "2025"
}

@article{Shi:2024vki,
    author = "Shi, Zijian and Zhang, Xiangdong and Ma, Yongge",
    title = "{Higher-dimensional quantum Oppenheimer-Snyder model}",
    eprint = "2408.15821",
    archivePrefix = "arXiv",
    primaryClass = "gr-qc",
    doi = "10.1103/PhysRevD.110.104074",
    journal = "Phys. Rev. D",
    volume = "110",
    number = "10",
    pages = "104074",
    year = "2024"
}

@article{Zhang:2021wex,
    author = "Zhang, Cong and Ma, Yongge and Song, Shupeng and Zhang, Xiangdong",
    title = "{Loop quantum deparametrized Schwarzschild interior and discrete black hole mass}",
    eprint = "2107.10579",
    archivePrefix = "arXiv",
    primaryClass = "gr-qc",
    doi = "10.1103/PhysRevD.105.024069",
    journal = "Phys. Rev. D",
    volume = "105",
    number = "2",
    pages = "024069",
    year = "2022"
}

@article{Yang:2022aec,
    author = "Yang, Jinsong and Zhang, Cong and Zhang, Xiangdong",
    title = "{Alternative k=-1 loop quantum cosmology}",
    eprint = "2212.05748",
    archivePrefix = "arXiv",
    primaryClass = "gr-qc",
    doi = "10.1103/PhysRevD.107.046012",
    journal = "Phys. Rev. D",
    volume = "107",
    number = "4",
    pages = "046012",
    year = "2023"
}

@article{Zhang:2021zfp,
    author = "Zhang, Xiangdong and Long, Gaoping and Ma, Yongge",
    title = "{Loop quantum gravity and cosmological constant}",
    eprint = "2101.07527",
    archivePrefix = "arXiv",
    primaryClass = "gr-qc",
    doi = "10.1016/j.physletb.2021.136770",
    journal = "Phys. Lett. B",
    volume = "823",
    pages = "136770",
    year = "2021"
}

@article{Zhang:2011gn,
    author = "Zhang, Xiang-Dong and Ma, Yongge",
    editor = "Mena Marugan, Guillermo A. and Barbero, J. Fernando G. and Garay, Luis J. and Villasenor, Eduardo J. S. and Olmedo, Javier",
    title = "{Loop Quantum Brans-Dicke Theory}",
    eprint = "1111.2215",
    archivePrefix = "arXiv",
    primaryClass = "gr-qc",
    doi = "10.1088/1742-6596/360/1/012055",
    journal = "J. Phys. Conf. Ser.",
    volume = "360",
    pages = "012055",
    year = "2012"
}

@article{Zhang:2011vi,
    author = "Zhang, Xiangdong and Ma, Yongge",
    title = "{Extension of loop quantum gravity to $f(R)$ theories}",
    eprint = "1101.1752",
    archivePrefix = "arXiv",
    primaryClass = "gr-qc",
    doi = "10.1103/PhysRevLett.106.171301",
    journal = "Phys. Rev. Lett.",
    volume = "106",
    pages = "171301",
    year = "2011"
}

@article{newman_penrose,
    author = {Newman, Ezra and Penrose, Roger},
    title = {An Approach to Gravitational Radiation by a Method of Spin Coefficients},
    journal = {Journal of Mathematical Physics},
    volume = {3},
    number = {3},
    pages = {566-578},
    year = {1962},
    month = {05},
    issn = {0022-2488},
    doi = {10.1063/1.1724257},
    url = {https://doi.org/10.1063/1.1724257}
}

@article{Geroch1973,
  title = {A space-time calculus based on pairs of null directions},
  author = {Geroch, R. and Held, A. and Penrose, R.},
  journal = {Journal of Mathematical Physics},
  volume = {14},
  number = {7},
  pages = {874--881},
  year = {1973},
  month = {July},
  publisher = {American Institute of Physics},
  doi = {10.1063/1.1666410},
  url = {https://doi.org/10.1063/1.1666410}
}

@article{Teukolsky1973,
  title = {Perturbations of a Rotating Black Hole. I. Fundamental Equations for Gravitational, Electromagnetic, and Neutrino-Field Perturbations},
  author = {Teukolsky, Saul A.},
  journal = {The Astrophysical Journal},
  volume = {185},
  number = {2},
  pages = {635--648},
  year = {1973},
  month = {October},
  publisher = {American Astronomical Society},
  doi = {10.1086/152444},
  url = {https://doi.org/10.1086/152444},
  issn = {0004-637X},
  bibcode = {1973ApJ...185..635T}
}

@article{Love:1909yed,
  author  = {Love, A. E. H.},
  title   = {The yielding of the earth to disturbing forces},
  journal = {Proc. R. Soc. Lond. A},
  volume  = {82},
  pages   = {73},
  year    = {1909},
  doi     = {10.1098/rspa.1909.0008}
}

@article{Binnington:2009bb,
  author        = {Binnington, T. and Poisson, E.},
  title         = {Relativistic theory of tidal {Love} numbers},
  journal       = {Phys. Rev. D},
  volume        = {80},
  pages         = {084018},
  year          = {2009},
  doi           = {10.1103/PhysRevD.80.084018},
  eprint        = {0906.1366},
  archivePrefix = {arXiv}
}

@article{Damour:2009vw,
  title = {Relativistic tidal properties of neutron stars},
  author = {Damour, Thibault and Nagar, Alessandro},
  journal = {Phys. Rev. D},
  volume = {80},
  issue = {8},
  pages = {084035},
  numpages = {21},
  year = {2009},
  month = {Oct},
  publisher = {American Physical Society},
  doi = {10.1103/PhysRevD.80.084035},
  url = {https://doi.org/10.1103/PhysRevD.80.084035}
}

@misc{rodriguez2026love,
      title={Love numbers of black holes and compact objects}, 
      author={María J. Rodríguez and Luca Santoni and Adam R. Solomon},
      year={2026},
      eprint={2604.08653},
      archivePrefix={arXiv},
      primaryClass={gr-qc},
      url={https://arxiv.org/abs/2604.08653}
}

@misc{Rodriguez:2026iot,
  author        = {Rodr{\'i}guez, M. J. and Santoni, L. and Solomon, A. R.},
  title         = {Love numbers of black holes and compact objects},
  year          = {2026},
  month         = {Apr},
  eprint        = {2604.08653},
  archivePrefix = {arXiv}
}

@misc{Chakraborty:2026qru,
  author        = {Chakraborty, S. and Pani, P.},
  title         = {{Tidal Response of Compact Objects}},
  year          = {2026},
  eprint        = {2604.08679},
  archivePrefix = {arXiv},
  url           = {https://arxiv.org/abs/2604.08679}
}

@article{Gurlebeck:2015xpa,
  author        = {G{\"u}rlebeck, N.},
  title         = {No-hair theorem for {Black Holes} in {Astrophysical Environments}},
  journal       = {Phys. Rev. Lett.},
  volume        = {114},
  pages         = {151102},
  year          = {2015},
  doi           = {10.1103/PhysRevLett.114.151102},
  eprint        = {1503.03240},
  archivePrefix = {arXiv}
}

@article{Poisson:2014gka,
  author        = {Poisson, E.},
  title         = {Tidal deformation of a slowly rotating black hole},
  journal       = {Phys. Rev. D},
  volume        = {91},
  pages         = {044004},
  year          = {2015},
  doi           = {10.1103/PhysRevD.91.044004},
  eprint        = {1411.4711},
  archivePrefix = {arXiv}
}

@article{Chia:2020yla,
  author        = {Chia, H. S.},
  title         = {Tidal {Deformation} and {Dissipation} of {Rotating Black Holes}},
  journal       = {Phys. Rev. D},
  volume        = {104},
  pages         = {024013},
  year          = {2021},
  doi           = {10.1103/PhysRevD.104.024013},
  eprint        = {2010.07300},
  archivePrefix = {arXiv}
}

@article{Hui_2022,
doi = {10.1088/1475-7516/2022/01/032},
url = {https://doi.org/10.1088/1475-7516/2022/01/032},
year = {2022},
month = {jan},
publisher = {IOP Publishing},
volume = {2022},
number = {01},
pages = {032},
author = {Hui, Lam and Joyce, Austin and Penco, Riccardo and Santoni, Luca and Solomon, Adam R.},
title = {Ladder symmetries of black holes. Implications for love numbers and no-hair theorems},
journal = {Journal of Cosmology and Astroparticle Physics},
}

@article{PhysRevD.5.2403,
  title = {Nonexistence of Baryon Number for Black Holes. II},
  author = {Bekenstein, Jacob D.},
  journal = {Phys. Rev. D},
  volume = {5},
  issue = {10},
  pages = {2403--2412},
  numpages = {0},
  year = {1972},
  month = {May},
  publisher = {American Physical Society},
  doi = {10.1103/PhysRevD.5.2403},
  url = {https://link.aps.org/doi/10.1103/PhysRevD.5.2403}
}

@article{paniKerr,
  title = {Fermionic response of black holes in general relativity},
  author = {Chakraborty, Sumanta and Heidmann, Pierre and Pani, Paolo},
  journal = {Phys. Rev. D},
  volume = {113},
  issue = {6},
  pages = {L061503},
  numpages = {8},
  year = {2026},
  month = {Mar},
  publisher = {American Physical Society},
  doi = {10.1103/2yr1-9ymw},
  url = {https://link.aps.org/doi/10.1103/2yr1-9ymw}
}

@article{PANG2026140555,
title = {Fermionic Love number of Reissner-Nordström black holes},
journal = {Physics Letters B},
volume = {878},
pages = {140555},
year = {2026},
issn = {0370-2693},
doi = {https://doi.org/10.1016/j.physletb.2026.140555},
url = {https://www.sciencedirect.com/science/article/pii/S0370269326004089},
author = {Xiankai Pang and Yu Tian and Hongbao Zhang and Qingquan Jiang}
}

@misc{pang2026extremal,
      title={Extremal non-rotating black holes have no fermionic Love}, 
      author={Xiankai Pang and Yu Tian and Hongbao Zhang},
      year={2026},
      eprint={2608.15479},
      archivePrefix={arXiv},
      primaryClass={gr-qc},
      url={https://arxiv.org/abs/2608.15479}, 
}

@article{Hui:2021vcv,
doi = {10.1088/1475-7516/2022/01/032},
url = {https://doi.org/10.1088/1475-7516/2022/01/032},
year = {2022},
month = {jan},
publisher = {IOP Publishing},
volume = {2022},
number = {01},
pages = {032},
author = {Hui, Lam and Joyce, Austin and Penco, Riccardo and Santoni, Luca and Solomon, Adam R.},
title = {Ladder symmetries of black holes. Implications for love numbers and no-hair theorems},
journal = {Journal of Cosmology and Astroparticle Physics}
}

@article{Hui:2022vbh,
   title={Near-zone symmetries of Kerr black holes},
   volume={2022},
   ISSN={1029-8479},
   url={http://dx.doi.org/10.1007/JHEP09(2022)049},
   DOI={10.1007/jhep09(2022)049},
   number={9},
   journal={Journal of High Energy Physics},
   publisher={Springer Science and Business Media LLC},
   author={Hui, Lam and Joyce, Austin and Penco, Riccardo and Santoni, Luca and Solomon, Adam R.},
   year={2022}}

@article{Charalambous:2021kcz,
  author        = {Charalambous, P. and Dubovsky, S. and Ivanov, M. M.},
  title         = {Hidden {Symmetry} of {Vanishing Love}},
  journal       = {Phys. Rev. Lett.},
  volume        = {127},
  pages         = {101101},
  year          = {2021},
  doi           = {10.1103/PhysRevLett.127.101101},
  eprint        = {2103.01234},
  archivePrefix = {arXiv}
}

@article{Berens_2023,
doi = {10.1088/1475-7516/2023/06/056},
url = {https://doi.org/10.1088/1475-7516/2023/06/056},
year = {2023},
month = {jun},
publisher = {IOP Publishing},
volume = {2023},
number = {06},
pages = {056},
author = {Berens, Roman and Hui, Lam and Sun, Zimo},
title = {Ladder symmetries of black holes and de Sitter space:  love numbers and quasinormal modes},
journal = {Journal of Cosmology and Astroparticle Physics}
}

@article{Zhouprl,
  title = {Vanishing of Black Hole Tidal Love Numbers from Scattering Amplitudes},
  author = {Ivanov, Mikhail M. and Zhou, Zihan},
  journal = {Phys. Rev. Lett.},
  volume = {130},
  issue = {9},
  pages = {091403},
  numpages = {6},
  year = {2023},
  month = {Mar},
  publisher = {American Physical Society},
  doi = {10.1103/PhysRevLett.130.091403},
  url = {https://link.aps.org/doi/10.1103/PhysRevLett.130.091403}
}

@book{Thiemann_2007, place={Cambridge}, series={Cambridge Monographs on Mathematical Physics}, title={Modern Canonical Quantum General Relativity}, publisher={Cambridge University Press}, author={Thiemann, Thomas}, year={2007}, collection={Cambridge Monographs on Mathematical Physics}}

@article{doi:10.1142/S0218271807010894,
author = {HAN, MUXIN and MA, YONGGE and HUANG, WEIMING},
title = {FUNDAMENTAL STRUCTURE OF LOOP QUANTUM GRAVITY},
journal = {International Journal of Modern Physics D},
volume = {16},
number = {09},
pages = {1397-1474},
year = {2007},
doi = {10.1142/S0218271807010894},
URL = { 
    
        https://doi.org/10.1142/S0218271807010894},
eprint = { https://doi.org/10.1142/S0218271807010894}
}

@article{maPhysRevD.94.044003,
  title = {New volume and inverse volume operators for loop quantum gravity},
  author = {Yang, Jinsong and Ma, Yongge},
  journal = {Phys. Rev. D},
  volume = {94},
  issue = {4},
  pages = {044003},
  numpages = {16},
  year = {2016},
  month = {Aug},
  publisher = {American Physical Society},
  doi = {10.1103/PhysRevD.94.044003},
  url = {https://link.aps.org/doi/10.1103/PhysRevD.94.044003}
}

@article{YANG2015343,
title = {New Hamiltonian constraint operator for loop quantum gravity},
journal = {Physics Letters B},
volume = {751},
pages = {343-347},
year = {2015},
issn = {0370-2693},
doi = {https://doi.org/10.1016/j.physletb.2015.10.062},
url = {https://www.sciencedirect.com/science/article/pii/S0370269315008217},
author = {Jinsong Yang and Yongge Ma}
}

@Article{universe9070313,
AUTHOR = {Zhang, Xiangdong},
TITLE = {Loop Quantum Black Hole},
JOURNAL = {Universe},
VOLUME = {9},
YEAR = {2023},
NUMBER = {7},
ARTICLE-NUMBER = {313},
URL = {https://www.mdpi.com/2218-1997/9/7/313},
ISSN = {2218-1997}
}

@article{singhPhysRevLett.121.241301,
  title = {Quantum Transfiguration of Kruskal Black Holes},
  author = {Ashtekar, Abhay and Olmedo, Javier and Singh, Parampreet},
  journal = {Phys. Rev. Lett.},
  volume = {121},
  issue = {24},
  pages = {241301},
  numpages = {5},
  year = {2018},
  month = {Dec},
  publisher = {American Physical Society},
  doi = {10.1103/PhysRevLett.121.241301},
  url = {https://link.aps.org/doi/10.1103/PhysRevLett.121.241301}
}

@article{zhangxdPhysRevD.110.026002,
  title = {Effective four-dimensional loop quantum black hole with a cosmological constant},
  author = {Lin, Jianhui and Zhang, Xiangdong},
  journal = {Phys. Rev. D},
  volume = {110},
  issue = {2},
  pages = {026002},
  numpages = {14},
  year = {2024},
  month = {Jul},
  publisher = {American Physical Society},
  doi = {10.1103/PhysRevD.110.026002},
  url = {https://link.aps.org/doi/10.1103/PhysRevD.110.026002}
}

@article{gambiniPhysRevLett.110.211301,
  title = {Loop Quantization of the Schwarzschild Black Hole},
  author = {Gambini, Rodolfo and Pullin, Jorge},
  journal = {Phys. Rev. Lett.},
  volume = {110},
  issue = {21},
  pages = {211301},
  numpages = {4},
  year = {2013},
  month = {May},
  publisher = {American Physical Society},
  doi = {10.1103/PhysRevLett.110.211301},
  url = {https://link.aps.org/doi/10.1103/PhysRevLett.110.211301}
}

@Article{martinuniverse6080125,
AUTHOR = {Bojowald, Martin},
TITLE = {Black-Hole Models in Loop Quantum Gravity},
JOURNAL = {Universe},
VOLUME = {6},
YEAR = {2020},
NUMBER = {8},
ARTICLE-NUMBER = {125},
URL = {https://www.mdpi.com/2218-1997/6/8/125},
ISSN = {2218-1997}
}

@article{brahmaPhysRevD.92.045043,
  title = {Covariance in models of loop quantum gravity: Spherical symmetry},
  author = {Bojowald, Martin and Brahma, Suddhasattwa and Reyes, Juan D.},
  journal = {Phys. Rev. D},
  volume = {92},
  issue = {4},
  pages = {045043},
  numpages = {16},
  year = {2015},
  month = {Aug},
  publisher = {American Physical Society},
  doi = {10.1103/PhysRevD.92.045043},
  url = {https://link.aps.org/doi/10.1103/PhysRevD.92.045043}
}

@article{martinPhysRevD.102.046006,
  title = {No-go result for covariance in models of loop quantum gravity},
  author = {Bojowald, Martin},
  journal = {Phys. Rev. D},
  volume = {102},
  issue = {4},
  pages = {046006},
  numpages = {7},
  year = {2020},
  month = {Aug},
  publisher = {American Physical Society},
  doi = {10.1103/PhysRevD.102.046006},
  url = {https://link.aps.org/doi/10.1103/PhysRevD.102.046006}
}

@article{zhangconPhysRevD.111.L081504,
  title = {Black holes and covariance in effective quantum gravity},
  author = {Zhang, Cong and Lewandowski, Jerzy and Ma, Yongge and Yang, Jinsong},
  journal = {Phys. Rev. D},
  volume = {111},
  issue = {8},
  pages = {L081504},
  numpages = {7},
  year = {2025},
  month = {Apr},
  publisher = {American Physical Society},
  doi = {10.1103/PhysRevD.111.L081504},
  url = {https://link.aps.org/doi/10.1103/PhysRevD.111.L081504}
}

@article{zhangcd6ks-d576,
  title = {Black holes and covariance in effective quantum gravity: A solution without Cauchy horizons},
  author = {Zhang, Cong and Lewandowski, Jerzy and Ma, Yongge and Yang, Jinsong},
  journal = {Phys. Rev. D},
  volume = {112},
  issue = {4},
  pages = {044054},
  numpages = {18},
  year = {2025},
  month = {Aug},
  publisher = {American Physical Society},
  doi = {10.1103/d6ks-d576},
  url = {https://link.aps.org/doi/10.1103/d6ks-d576}
}

@article{1tyh-87sr,
  title = {Black holes in effective loop quantum gravity: Covariant holonomy modifications},
  author = {Belfaqih, Idrus Husin and Bojowald, Martin and Brahma, Suddhasattwa and Duque, Erick I.},
  journal = {Phys. Rev. D},
  volume = {112},
  issue = {4},
  pages = {046022},
  numpages = {54},
  year = {2025},
  month = {Aug},
  publisher = {American Physical Society},
  doi = {10.1103/1tyh-87sr},
  url = {https://link.aps.org/doi/10.1103/1tyh-87sr}
}

@article{rvm2-hwx9,
  title = {Covariant effective spacetimes of spherically symmetric electrovacuum with a cosmological constant},
  author = {Yang, Jinsong and Zhang, Cong and Ma, Yongge},
  journal = {Phys. Rev. D},
  volume = {112},
  issue = {6},
  pages = {064049},
  numpages = {21},
  year = {2025},
  month = {Sep},
  publisher = {American Physical Society},
  doi = {10.1103/rvm2-hwx9},
  url = {https://link.aps.org/doi/10.1103/rvm2-hwx9}
}

@article{13lp-hydg,
  title = {Love numbers of covariant loop quantum black holes},
  author = {Motaharfar, Meysam and Singh, Parampreet},
  journal = {Phys. Rev. D},
  volume = {112},
  issue = {6},
  pages = {066008},
  numpages = {26},
  year = {2025},
  month = {Sep},
  publisher = {American Physical Society},
  doi = {10.1103/13lp-hydg},
  url = {https://link.aps.org/doi/10.1103/13lp-hydg}
}

@article{aos1,
  title = {Quantum Transfiguration of Kruskal Black Holes},
  author = {Ashtekar, Abhay and Olmedo, Javier and Singh, Parampreet},
  journal = {Phys. Rev. Lett.},
  volume = {121},
  issue = {24},
  pages = {241301},
  numpages = {5},
  year = {2018},
  month = {Dec},
  publisher = {American Physical Society},
  doi = {10.1103/PhysRevLett.121.241301},
  url = {https://link.aps.org/doi/10.1103/PhysRevLett.121.241301}
}

@article{aos2,
  title = {Quantum extension of the Kruskal spacetime},
  author = {Ashtekar, Abhay and Olmedo, Javier and Singh, Parampreet},
  journal = {Phys. Rev. D},
  volume = {98},
  issue = {12},
  pages = {126003},
  numpages = {29},
  year = {2018},
  month = {Dec},
  publisher = {American Physical Society},
  doi = {10.1103/PhysRevD.98.126003},
  url = {https://link.aps.org/doi/10.1103/PhysRevD.98.126003}
}

@article{aostln,
  title = {Loop quantum gravitational signatures via Love numbers},
  author = {Motaharfar, Meysam and Singh, Parampreet},
  journal = {Phys. Rev. D},
  volume = {111},
  issue = {10},
  pages = {106018},
  numpages = {13},
  year = {2025},
  month = {May},
  publisher = {American Physical Society},
  doi = {10.1103/PhysRevD.111.106018},
  url = {https://link.aps.org/doi/10.1103/PhysRevD.111.106018}
}

@article{cardosoPhysRevD.100.124037,
  title = {Gravitational waves and higher dimensions: Love numbers and Kaluza-Klein excitations},
  author = {Cardoso, Vitor and Gualtieri, Leonardo and Moore, Christopher J.},
  journal = {Phys. Rev. D},
  volume = {100},
  issue = {12},
  pages = {124037},
  numpages = {8},
  year = {2019},
  month = {Dec},
  publisher = {American Physical Society},
  doi = {10.1103/PhysRevD.100.124037},
  url = {https://link.aps.org/doi/10.1103/PhysRevD.100.124037}
}

@article{Kol:2012,
  author  = {Kol, Barak and Smolkin, Michael},
  title   = {Black hole stereotyping: induced gravito-static polarization},
  journal = {Journal of High Energy Physics},
  volume  = {2012},
  number  = {2},
  pages   = {10},
  year    = {2012},
  doi     = {10.1007/JHEP02(2012)010}
}

@article{Cardoso:2019,
  author  = {Cardoso, Vitor and Pani, Paolo},
  title   = {Testing the nature of dark compact objects: a status report},
  journal = {Living Reviews in Relativity},
  volume  = {22},
  number  = {1},
  pages   = {4},
  year    = {2019},
  doi     = {10.1007/s41114-019-0020-4}
}

@inbook{Maggio_2021,
   title={Testing the Nature of Dark Compact Objects with Gravitational Waves},
   ISBN={9789811547027},
   url={http://dx.doi.org/10.1007/978-981-15-4702-7_29-1},
   DOI={10.1007/978-981-15-4702-7_29-1},
   booktitle={Handbook of Gravitational Wave Astronomy},
   publisher={Springer Singapore},
   author={Maggio, Elisa and Pani, Paolo and Raposo, Guilherme},
   year={2021},
   pages={1–37} }

@article{cardoso2,
  title = {Testing strong-field gravity with tidal Love numbers},
  author = {Cardoso, Vitor and Franzin, Edgardo and Maselli, Andrea and Pani, Paolo and Raposo, Guilherme},
  journal = {Phys. Rev. D},
  volume = {95},
  issue = {8},
  pages = {084014},
  numpages = {25},
  year = {2017},
  month = {Apr},
  publisher = {American Physical Society},
  doi = {10.1103/PhysRevD.95.084014},
  url = {https://link.aps.org/doi/10.1103/PhysRevD.95.084014}
}

@article{cardoso3,
  title = {Testing strong-field gravity with tidal Love numbers},
  author = {Cardoso, Vitor and Franzin, Edgardo and Maselli, Andrea and Pani, Paolo and Raposo, Guilherme},
  journal = {Phys. Rev. D},
  volume = {95},
  issue = {8},
  pages = {084014},
  numpages = {25},
  year = {2017},
  month = {Apr},
  publisher = {American Physical Society},
  doi = {10.1103/PhysRevD.95.084014},
  url = {https://link.aps.org/doi/10.1103/PhysRevD.95.084014}
}

@article{Ma:2024few,
  author        = {Ma, L. and Wu, Z.-H. and Pang, Y. and Lu, H.},
  title         = {Charging the {Love} numbers: {Charged} scalar response coefficients of {Kerr-Newman} black holes},
  journal       = {Phys. Rev. D},
  volume        = {111},
  pages         = {044003},
  year          = {2025},
  doi           = {10.1103/PhysRevD.111.044003},
  eprint        = {2408.10352},
  archivePrefix = {arXiv}
}

@misc{Pereniguez:2025jxq,
  author        = {Pere{\~n}iguez, D. and Karnickis, E.},
  title         = {On the non-zero {Love} numbers of magnetic black holes},
  year          = {2025},
  month         = {Sept},
  eprint        = {2509.12418},
  archivePrefix = {arXiv},
  doi           = {10.48550/arXiv.2509.12418}
}

@article{dynamical1,
  title = {Dynamical tidal Love numbers of Kerr-like compact objects},
  author = {Chakraborty, Sumanta and Maggio, Elisa and Silvestrini, Michela and Pani, Paolo},
  journal = {Phys. Rev. D},
  volume = {110},
  issue = {8},
  pages = {084042},
  numpages = {27},
  year = {2024},
  month = {Oct},
  publisher = {American Physical Society},
  doi = {10.1103/PhysRevD.110.084042},
  url = {https://link.aps.org/doi/10.1103/PhysRevD.110.084042}
}

@misc{dynamical2,
      title={Dynamical Love Numbers for Kerr Black Holes}, 
      author={Malcolm Perry and Maria J. Rodriguez},
      year={2023},
      eprint={2310.03660},
      archivePrefix={arXiv},
      primaryClass={gr-qc},
      url={https://arxiv.org/abs/2310.03660}, 
}

@article{dynamical3,
  title = {Dynamical Love numbers of black holes: Theory and gravitational waveforms},
  author = {Chakraborty, Sumanta and De Luca, Valerio and Gualtieri, Leonardo and Pani, Paolo},
  journal = {Phys. Rev. D},
  volume = {112},
  issue = {10},
  pages = {104015},
  numpages = {18},
  year = {2025},
  month = {Nov},
  publisher = {American Physical Society},
  doi = {10.1103/fr3y-s1sz},
  url = {https://link.aps.org/doi/10.1103/fr3y-s1sz}
}

@article{dynamical4,
  title = {Relativistic and Dynamical Love Numbers},
  author = {Hegade K. R., Abhishek and Kwon, K. J. and Venumadhav, Tejaswi and Yu, Hang and Yunes, Nicolas},
  journal = {Phys. Rev. Lett.},
  volume = {136},
  issue = {7},
  pages = {071401},
  numpages = {7},
  year = {2026},
  month = {Feb},
  publisher = {American Physical Society},
  doi = {10.1103/1wdp-6x27},
  url = {https://link.aps.org/doi/10.1103/1wdp-6x27}
}

@misc{dynamical5,
      title={Dynamical tidal Love numbers of black holes under generic perturbations: Connecting black hole perturbation theory with effective field theory}, 
      author={Sumanta Chakraborty and M. V. S Saketh and Tanja Hinderer and Jan Steinhoff},
      year={2026},
      eprint={2605.00693},
      archivePrefix={arXiv},
      primaryClass={gr-qc},
      url={https://arxiv.org/abs/2605.00693}, 
}

@misc{dynamical6,
      title={Dynamical tidal response of neutron stars: From effective field theory to gravitational waveforms}, 
      author={Thomas Apostolidis and Valerio De Luca and Leonardo Gualtieri and Takuya Katagiri and Paolo Pani and Luca Santoni},
      year={2026},
      eprint={2606.19446},
      archivePrefix={arXiv},
      primaryClass={gr-qc},
      url={https://arxiv.org/abs/2606.19446}, 
}

@misc{shi2026lqginspiredblackholesolutions,
      title={LQG-inspired black hole solutions in (2+1)-dimensions}, 
      author={Zijian Shi and Xiangdong Zhang},
      year={2026},
      eprint={2609.23044},
      archivePrefix={arXiv},
      primaryClass={gr-qc},
      url={https://arxiv.org/abs/2609.23044}, 
}

\end{document}